\documentclass[%
notitlepage,
superscriptaddress,
nofootinbib,
amsmath,
amssymb,
aps,
twocolumn
]{revtex4-2}

\usepackage{graphicx}% Include figure files
\usepackage{dcolumn}% Align table columns on decimal point
\usepackage{bm}% bold math
\usepackage{mathtools}
\usepackage{amsmath}
\usepackage{amssymb}
\usepackage{setspace}% fixes weird extra space that got inserted into the appendix
\usepackage[hidelinks]{hyperref}% add hypertext capabilities

\usepackage[dvipsnames, usenames]{xcolor}

\newcommand{\be}{\begin{equation}}
\newcommand{\ee}{\end{equation}}
\newcommand{\bea}{\begin{eqnarray}}
\newcommand{\eea}{\end{eqnarray}}

\begin{document}

\title{Notes on Vacuum Critical Collapse}

\author{Frans Pretorius}
\email{fpretori@princeton.edu}
\affiliation{Department of Physics, Princeton University, Princeton, New Jersey
08544, USA.}
\affiliation{Leinweber Forum for Theoretical Physics --- Princeton University, Princeton, NJ 08544, USA}

\date{\today} 
\begin{abstract}
Based on a numerical study of gravitational collapse of pure gravitational waves
in axisymmetry, we {\em speculate} that critical phenomena approaching the threshold
of black hole formation exhibit the following properties. 
(a) The generic threshold solution features an approximate equipartition
of plus and cross polarized gravitational wave energy. The latter requires
the spacetime to possess so-called {\em twist}. Moreover, twist-free axisymmetric, vacuum
spacetimes, though a self-consistent truncation of the field equations,
have critical solutions that are {\em unstable} to cross-polarized gravitational
wave perturbations. (b) Bifurcation is part of the threshold dynamics.
(c) Between episodes of bifurcation, there are episodes of approximately
discrete self-similar collapse, however the self-similar scaling is asymmetric,
leading to an ever more prolate core that eventually bifurcates.

\end{abstract}

\maketitle

\section{Introduction} \label{intro}

Over three decades ago Choptuik discovered critical phenomena in gravitational collapse,
studying the massless scalar field in spherical symmetry~\cite{Choptuik:1992jv}. 
Critical phenomena here refers to the behavior of the matter and spacetime when evolving initial
data that is close to the threshold of black hole formation. Most remarkable in this
regard is that the threshold solution is a universal
scale invariant solution, and it imbues near threshold solutions with universal
power-law scaling relations governing their key properties, including the mass
of black holes that form above threshold, and the maximum curvature reached
below threshold~\cite{Garfinkle:1998va}. Since then, near-threshold behavior has been studied in
numerous other scenarios---see~\cite{Gundlach:2025yje} for a recent review. This includes
the case of critical collapse in vacuum, the focus of this work, where the source
of spacetime curvature is pure gravitational wave energy. 

The seminal result in vacuum critical collapse is described in the paper of 
Abrahams and Evans~\cite{Abrahams:1993wa,Abrahams:1994nw}, who 
found evidence for critical phenomena in the collapse of even parity, or twist-free Brill waves~\cite{Brill59} 
in axisymmetry.
What is an ongoing puzzle in this field is the trouble many have had over the years attempting
to reproduce the results of Abrahams and Evans~\cite{Alcubierre:1999ex,Garfinkle:2000hd,
Rinne:2005df,Rinne:2008tk,Sorkin:2009wh,Sorkin:2010tm,Hilditch:2013cba,Hilditch:2015aba,Hilditch:2017dnw,
Khirnov:2018rjc,Ledvinka:2021rve,Fernandez:2022hyx,Renkhoff:2023nfw,Baumgarte:2023tdh,Cors:2023ncc,
Baumgarte:2023saw,Baumgarte:2026pqr,Adhikari:2026ddm},
with more recent efforts
claiming this may be due to the vacuum problem not having universality,
or at least not the same strict sense of universality as found by Choptuik
in the Einstein-Klein-Gordon system. However, an alternative explanation is that
none of these studies were able to tune sufficiently close to threshold 
to clearly see the emergence of the underlying universal scaling solution.
The argument for the latter is as follows. A universal threshold solution
that can be uncovered by tuning a single order parameter implies
the exact threshold solution is one-mode unstable---it is this growing
mode that eventually causes collapse to a black hole or dispersal, and
tuning then effectively is suppressing the amplitude of this mode.
However the converse is that there are infinitely many stable modes that are
initial data dependent and decay approaching the threshold;  there is no
reason to expect that their decay rates should be sufficiently large to
cleanly reveal a good approximation to the critical solution with only ``modest''
fine tuning.

One common issue achieving adequate fine tuning has been finding dynamical 
gauge (coordinate) conditions that are well adapted to uncovering
the near-threshold behavior. In this regard, it is crucial to not manifest a coordinate singularity
before the outcome can be determined, and almost as important is maintaining
an efficient representation of the metric to allow numerical evolution
without needing excessive computational resources. This motivated us to 
attempt a new attack on the vacuum collapse problem using maximal
slicing with a zero shift vector. Though in the process the following
puzzle crystallized, that diverted the focus of the project to the results
presented here. Imagine what would be the {\em generic}, axisymmetric vacuum 
threshold set up (we speculate a bit on removing the axisymmetric restriction
in the conclusions). This would be a concentration of gravitational wave energy
that generically contains both the plus and cross polarized degrees
of freedom allowed by general relativity. How then can the Abrahams and Evans
solution be relevant to the generic collapse threshold problem
if it only contains plus polarized gravitational waves?

Perhaps the most obvious reasonable answer to the above question is that since
there is qualitatively no local difference in how a plus versus cross
polarized wave distorts spacetime, there is a one-parameter family
of universal threshold solutions, where that parameter is initial data
dependent and simply characterizes the fraction of the energy of the threshold
in plus versus cross polarized degrees of freedom. However, from a global perspective in axisymmetry
there is a qualitative distinction between these two polarizations 
stemming from their different parities : at the nonlinear level, demanding even parity
is a self-consistent truncation of the field equations, whereas odd parity is not.
I.e., squares (etc.) of even parity modes can only produce additional even parity modes,
whereas nonlinear perturbations of odd parity modes produce both even and odd parity
modes. A second answer then to the puzzle posed above is, if the Abrahams and Evans
solution is the generic solution, that implies any odd parity perturbation must
be part of its stable, decaying mode spectrum. The third answer is the converse : the 
Abrahams and Evans solution is {\em unstable} to cross polarized perturbations.
The main goal of this work is to present evidence that the latter is closer to the
correct answer, and give the first (to our knowledge) description of
an axisymmetric vacuum near-threshold solution containing
both polarizations of gravitational waves (questions of universality 
aside).

An outline of the rest of the paper is as follows.
We describe our formalism, initial data and numerical
methods in Sec.~\ref{formalism}. In Sec.~\ref{results}
we present our main results, first describing
the near-threshold solution arising from one family of cross polarized Brill
initial data (or sometimes called generalized Brill initial
data~\cite{Rinne:2005df}), then giving evidence
that at least one, near-threshold solution arising
from a plus polarized Brill initial data family is 
unstable to a cross polarized perturbation.
Concluding remarks are given in Sec.~\ref{conclusion}.
In the appendix we give some convergence results of our numerical
solutions.
We use geometric units where the speed of light $c=1$ and Newton's constant $G=1$,
and use the $-+++$ signature for the spacetime metric.

\section{Formalism} \label{formalism}
Here we briefly describe the set of equations, formalism, initial data and numerical
methods we use. More details will be provided in an upcoming work~\cite{upcoming}.

We solve the vacuum Einstein field equations
\be\label{EFE}
G_{ab} = 0
\ee
for the metric tensor $g_{ab}$
\be
ds^2 = g_{ab} dx^a dx^b, 
\ee
where $G_{ab}$ is the Einstein tensor (equivalently the Ricci tensor in vacuum).
We rewrite the metric in $3+1$ form
\be
ds^2 = -\alpha^2 dt^2 + h_{ij} (dx^i + \beta^i dt) (dx^j + \beta^j dt),
\ee
where $\alpha$ is the lapse function, $\beta^j$ the shift vector, and 
$h_{ij}$ the spatial metric of $t={\rm const.}$ foliations of spacetime.

Given this $3+1$ split, we re-write the Einstein equations using the
so-called Z4C formalism\cite{Bernuzzi:2009ex,Weyhausen:2011cg}. For brevity we do not list these equations here,
noting that the equations we use are as given in~\cite{Weyhausen:2011cg}, with the following
key modifications. First, we use Cartesian-like spatial coordinates $(x,y,z)$, but compactify to spatial
infinity via
\be
\bar{x}^i=\tan(\pi x^i/2).
\ee
The code discretizes the compactified domain $x^i \in -1..1$, but stores
the ``regular'' $\bar{x}^i$ components of the metric and extrinsic
curvature, with any asymptotically singular functions arising from
the coordinate transformation analytically factored out (this approach
we use is identical to that described in~\cite{Pretorius:2004jg} for a harmonic evolution scheme).
Second, as here we restrict to axisymmetric spacetimes,
for computational efficiency we align the symmetry axis with $y=0$,
and only evolve the slice $x \in[-1..1], y\in [0..1], z=0$ 
using the modified Cartoon method~\cite{Pretorius:2004jg} (based on the original Cartoon method~\cite{Alcubierre:1999ab}). 
Dirichlet boundary conditions at $x=\pm 1, y=1$ are specified consistent
with Minkowski spacetime in standard Cartesian coordinates, and regularity conditions
are set at $y=0$ (calculated as described in~\cite{Pretorius:2004jg}).

\subsection{Coordinate(gauge) conditions}\label{formalism_gauge}
We aimed to use maximal slicing with a zero shift vector for two
heuristic reasons. First, we believe elliptic gauge conditions that can instantaneously
react to the ever smaller spatio-temporal scales that become relevant as the expected (approximate) self similar
solution unfolds is important to tune close to threshold. Second, that because of the relatively
complicated curvature structures that prior studies have shown unfolds with tuning, 
a gauge condition that can at least keep some properties of the spatial geometry
smooth and free of small scale features is desirable. If maximal slicing
is used, a zero shift vector ensures that the spatial volume element is constant
with time. Unfortunately, it turns out that exact maximal slicing with zero shift within
the Z4C formalism results in a weakly hyperbolic evolution scheme (more details
of this will be presented in~\cite{upcoming}). Instead then, we use the following
driver conditions to attempt to evolve as close to maximal/zero-shift as 
possible. First, we introduce an auxiliary variable $Q(t,x^i)$ that solves
the maximal slicing condition with a damping term $\kappa$ ~\cite{Baumgarte:2010nure} :
\be
D^2 Q = Q\Big(A^i{}_j A^j{}_i + \tfrac13 K^2 - 3\kappa_1(1+\kappa_2)\,\Theta\Big) + \kappa\,K
 + \beta^k\partial_k K.
\label{Q_eqn}
\ee
In the above, $D^2$ is the covariant spatial Laplacian operator,
$A^i_j$ the trace-free extrinsic curvature tensor, $K$ the trace
of the extrinsic curvature, $\kappa_1$ and $\kappa_2$ are
Z4C-constraint damping parameters, and $\Theta$ is the Z4C constraint
variable~\cite{Weyhausen:2011cg}\footnote{In the code we further multiply the right
hand side of (\ref{Q_eqn}) by a radial cutoff function that smoothly
goes from $1$ to $0$ as $\bar{r}$ goes from $2.5\bar{r}_0$ to $6.25\bar{r}_0$ (\ref{P_ID}).
The reason is to improve the convergence of the multigrid iteration discussed in
the following subsection,
which is adversely affected by the combination of compactification
and the presence of a ``naturally'' decaying right hand side.}.
We then evolve the lapse according to~\cite{Bona:1994dr,Balakrishna:1996fe}
\be
\partial_t\alpha = -q_1\,\alpha (K-2\Theta)
  \;-\; \kappa_d\,\big(\alpha - Q\big),
\label{alpha_eqn}
\ee
where $q_1$ and $\kappa_d$ are constant parameters.
For the shift vector, we use a Gamma-driver type condition
with a damping term~\cite{Alcubierre:2000yz,Alcubierre:2002kk}
\be
\partial_t \beta^i =
\mu_0\,\alpha^2\big(\tilde\Gamma^i - \tilde\Gamma^i_{\rm flat}\big) - \kappa_{b} \beta^i,
\label{shift_eqn}
\ee
where $\mu_0$ and $k_b$ are constant parameters,
$\tilde\Gamma^i$ is the usual Z4C trace of the conformal connection, that evaluates to
$\tilde\Gamma^i_{\rm flat}$ in Minkowski
spacetime in our compactified coordinate system.

\subsection{Initial Data}\label{formalism_id}
We use a Brill-like ansatz for the initial data~\cite{Brill59}; specifically,
we set the initial extrinsic curvature to zero (time-symmetric),
and the initial spatial metric to
\bea
dl^2 = \psi^4 \big[ e^{2\bar{\rho}^2 f_P}(d\bar{\rho}^2 + d\bar{x}^2) + \bar{\rho}^2 d\phi^2 +  \nonumber\\ 
                    2 \bar{\rho}^2 (\omega_{\bar{\rho}} d\bar{\rho} + \omega_{\bar{x}} d\bar{x})d\phi\big],
\eea
where $\bar{\rho}=\sqrt{\bar{y}^2+\bar{z}^2}$, $\bar{r}=\sqrt{\bar{\rho}^2 + \bar{x}^2}$,
the azimuthal Killing vector 
$(\partial/\partial \phi)^a = \bar{y} (\partial/\partial \bar{z})^a - \bar{z} (\partial/\partial \bar{y})^a $,
$f_P(\bar{r})$ is a freely specifiable function controlling the plus-polarized initial
data content, while a ``potential'' function $f_X(\bar{r})$ giving 
$(\omega_{\bar{\rho}},\omega_{\bar{x}})=(\partial_{\bar{x}} (\bar{\rho}^2 f_X),-\partial_{\bar{\rho}} (\bar{\rho}^2 f_X))$
controls the cross-polarized initial data content (though again, note that 
$f_X$ by itself will source plus-polarized content at the nonlinear level).
The Hamiltonian constraint is solved at $t=0$ to give the conformal factor $\psi$,
the maximal slicing condition gives $\alpha(t=0)=1$ (due to time-symmetry), and we initialize
$\beta^i(t=0)=0$.

For the freely specifiable functions we choose piece-wise polynomials of the form
\bea
f_X(\bar{r})=A_X \frac{(4 \bar{r})^6(\bar{r}-\bar{r}_0)^6}{\bar{r}_0^{12}}, \ \bar{r}<\bar{r}_0 \ (0\ {\rm elsewhere}), \label{X_ID}\\
f_P(\bar{r})=A_P \frac{(4 \bar{r})^8(\bar{r}-\bar{r}_0)^8}{\bar{r}_0^{16}}, \ \bar{r}<\bar{r}_0 \ (0\ {\rm elsewhere}).\ \label{P_ID}
\eea

In this paper, we study three families of initial data, summarized in Table~\ref{table}
below, where we also describe other key parameters of the numerical evolutions.
In all cases we tune to threshold using the amplitude parameters $A_X$
and/or $A_P$.

\subsection{Numerical methods}\label{formalism_numerics}
We discretize the evolution equations using standard fourth-order accurate
finite difference methods, and evolve them in time with a fourth-order Runge-Kutta scheme.
We discretize the elliptic equations with standard second-order accurate
finite difference methods, and solve them with a full approximation storage (FAS) multigrid (MG) 
algorithm~\cite{Brandt1977}. We use Berger and Oliger style adaptive mesh refinement (AMR)~\cite{Berger:1984zza}, 
with $2:1$ spatial refinement and time subcycling, as implemented
with the PAMR/AMRD libraries, which incorporates elliptic equations
into the hyperbolic evolution scheme using the algorithm presented in~\cite{Pretorius:2005ua}.

To establish convergence and estimate numerical errors, up to four
characteristic resolutions were used, labeled by the base resolution
mesh spacings : $h, 2h/3, h/2, h/4$, with $h=1/16$ (though the base level
is always fully refined, giving an effective minimum base level resolution
of $1/32$).
AMRD builds
the mesh hierarchy controlled (primarily) by a maximum one-step truncation error estimate parameter $\tau_{max}$.
We use a level $L$-dependent $\tau_{max}$ of the form 
\bea
\tau_{max}&=&\tau_{max0}, \ \ \ L\le L_m \nonumber,\\
          &=&\tau_{max0}\cdot s^{(L-L_m)}, \ \ \ L > L_m. \label{tau_def}
\eea
The base resolution is L$=1$, and for the set of results presented here
we used $L_m=6$ and $s=0.5$. The reason for this scaling is from an
observation that without it, the AMR-algorithm appears to over-refine
unfolding small scale features. If computational resources were unlimited
this would not be an issue, but the above level-dependent scaling
is necessary to be able to tune as close to threshold as we have
with the limited computational resources we have access to.
We choose $\tau_{max0}=(64,19,8,1)\times 10^{-4}$, corresponding to 
resolution labels $h, 2h/3, h/2, h/4$ respectively. 
This initially results in 5 levels of refinement for the cases presented here,
and as many as 14 levels at late times in some of the most fine-tuned dispersal cases (see Table~\ref{table}),
with putative black hole forming cases stopped (or crash due to MG failure) one to two
levels deeper.
Key convergence tests and a discussion of error estimates from solutions
obtained with such hierarchies are presented in Appendix~\ref{App_convergence}.

Several factors prevent tuning further to the practical maximum
allowed by double precision floating point arithmetic. For the higher resolution
grids it is simply that the runs became too computationally expensive. For lower
resolution grids, in particular the plus polarized Brill initial data,
it is often a MG failure, and future work will focus on increasing its robustness.
In some cases the smaller $\kappa_d=500$ driver parameter in (\ref{alpha_eqn})
is not adequate to keep $\alpha$ close to $Q$ during late stages of the collapse,
and in fact $\alpha$ goes negative, and shortly afterward the code crashes.
This led us to re-tune with the larger values of $\kappa_d$ shown in Table \ref{table},
which allows a decimal or two more of tuning, but such large parameters
tend to cause larger truncation error, leading to more refinement, and also threaten stiffness problems on coarser
refinement levels. Moreover, even with the largest $\kappa_d=8000$ we use,
at very late times in highly fine-tuned cases significant small scale features
do develop in the spatial volume element, which is exactly what we hoped to avoid
by using maximal slicing with zero shift (the latter stays small throughout). 
Future work will therefore also investigate improved methods to enforce closer
to exact maximal slicing during evolution.

\setlength{\tabcolsep}{6pt}
\begin{table*}[t] % [t] places it at the top of the page
  \centering
  \begin{tabular}{l c c c c c }
    \hline
    Label & $A^*_X$(\ref{X_ID}) & $A^*_P$(\ref{P_ID}) & $\kappa_d=\kappa_b$ (\ref{alpha_eqn},\ref{shift_eqn})  
          & Res. $h_i$ (decimals tuned) & L$_{max}(h_i)$  \\
    \hline
    Brill X$_{\kappa 0,hi}$ & $11.98...\pm0.04$ & 0 & 500 & h (10), h/2 (10) & 12,13 \\
    Brill X$_{\kappa 4,hi}$ (X$_{hi}$) & $11.98...\pm0.04$ & 0 & 2000 & h (13), h/2 (11) & 14,13 \\
    Brill X$_{\kappa 16,hi}$ & $11.98...\pm0.04$ & 0 & 8000 & h (11), 2h/3 (12), h/2 (11) &  13,13,12 \\
    Brill P$_{hi}$ & 0 & $97.4...\pm0.2$ & 2000 & h (9), h/2 (6), h/4 (4) & 13,12,10\\
    Brill X-perturbed P$_h$ & $0.85...\pm(0.03)$ & 96.25 & 2000 & h (8) & 13 \\
    Brill X-perturbed P$_{h/2}$ & $0.85...\pm(0.03)$ & 97.06 & 2000 & h/2 (5) & 12 \\
    Brill X-perturbed P$_{h/4}$ & $0.85...\pm(0.03)$ & 97.3016 & 2000 & h/4 (5) & 11 \\
    \hline
  \end{tabular}
  \caption{
  Parameters for the sets of evolutions discussed here. 
  For the critical amplitudes $A^*$, we only quote the number
  of decimals to within uncertainties coming from convergence analysis. 
  An exception is $A_P$ for the Brill X-perturbed P cases (split by resolution
  over the last three rows), which are listed
  exactly; with the way we have done this case's fine-tuning, in the continuum
  limit these would approach $A^*_P(1-10^{-3})$ of the Brill P case.
  The actual number of decimals specified in the most finely tuned cases
  are shown, per resolution, in the second to last column.
  We do not list the specific $A^*$'s as they would not be useful in 
  any independent effort to reproduce these results due to their
  exponential sensitivity to numerical errors (for example, 
  even differences in parallel distribution with PAMR start to perturb the threshold at the 6th to 8th 
  decimal, depending on resolution).
  The resolution is labeled by a fraction of the coarsest base ($L=1$) resolution $h=1/16$;
  the hierarchy is never shallower than $L=5$, and
  L$_{max}$ shows the maximum depth of the hierarchy that develops
  for the most finely tuned dispersal cases
  (we use a spatio-temporal refinement ratio of $2:1$). This
  empirically illustrates how much more ``challenging'' the Brill P-cases are,
  in that similar depths are reached compared to the most finely tuned X-cases,
  despite being significantly further from threshold.
  Key parameters common to all simulations are:
  $\bar{r}_0=0.2$ (\ref{X_ID}-\ref{P_ID}),
  $\kappa_1=0.5,\kappa_2=0,\kappa=25$ (\ref{Q_eqn}),
  $q_1=2.0$ (\ref{alpha_eqn}), $\mu_0=0.05$ (\ref{shift_eqn}), the
  Courant-Friedrichs-Lewy (CFL) factor = $0.05$, and the Kreiss-Oliger dissipation~\cite{Kreiss73} parameter = $0.1$. 
  For a reference physical scale, $M_{ADM}=0.0312\pm0.0002$ ($0.0439\pm0.0003$) 
  for the Brill X (Brill P and Brill X-perturbed P) initial data,
  where $M_{ADM}$ is the Arnowitt-Deser-Misner mass~\cite{Arnowitt:1962hi}.
  To avoid stiffness issues, both $\kappa_d$ and $\kappa_b$ (column 4) are
  capped per refinement level by $2/\Delta t_L$, where $\Delta_t$ is the coordinate
  time step of level $L$ (for the above runs, this is only triggered on levels $L\leq 4$,
  depending on the resolution and values for these parameters).
  \label{table}
  }
\end{table*}

\subsection{Diagnostics}

The main diagnostics we use to understand solution properties
are the Kretschmann Scalar 
\be
\mathcal{K} = R_{abcd} R^{abcd},\label{Kretch}
\ee
which in vacuum is equivalent to the square of the Weyl tensor $C_{abcd}$, and the Newman Penrose
scalars $\Psi_4$ and $\Psi_0$ to measure the radiative content of the spacetime~\cite{Newman:1961qr}.
For the tetrad used to construct $\Psi_4$ and $\Psi_0$ we simply use vectors tangent
to (uncompactified) coordinate spherical polar basis vectors. 

We have done some ``half-hearted'' searches for apparent horizons (AHs) in supercritical
cases (which otherwise are classified as supercritical based on a combination
of collapse of the lapse and blow-up of $\mathcal{K}$), in that we use an AH-finder imported
from the code described in~\cite{Pretorius:2004jg} that is not well-adapted to finding initial horizons
that are not close to coordinate spheres in shape, and we have not yet attempted to improve it in this
regard. As such, we have only found AHs for the supercritical cross polarized Brill initial data cases,
up to a decimal or two in fine tuning away from bifurcation. Below we will show
scaling relations for the {\em initial} (i.e. earliest time an AH is found) mass $M=\sqrt{A_{AH}/16/\pi}$ 
of the AH for these cases, where $A_{AH}$ is the proper area of the AH . This quantity is both slicing dependent,
and ignores any subsequent accretion, and so is a much more heuristic diagnostic 
for these evolutions compared to the maximum of $\mathcal{K}$ during sub-critical evolution,
which in part is why for this study we did not prioritize improving the robustness of the AH finder.

\section{Results} \label{results}

The analysis of our results we present here is very much colored by 
the expectation of universality as discovered by Choptuik for the massless
scalar field in spherical symmetry; in particular in extracting scaling exponents
in the approach to threshold (both in solution/moduli space, and
properties of nearest-to-threshold solutions),
as well as giving a detailed description of properties of the Brill X case (i.e.,
if vacuum threshold collapse is not universal in any sense, it is of arguable
interest to investigate this one case in any detail). However, to be clear,
given that we have only studied in detail the three one-parameter families
of initial data listed in Table~\ref{table}, we cannot make any claims, for or against,
whatever form of universality may hold. Instead, these results,
in our opinion, give strong impetus that future research pertaining
to vacuum critical collapse should be performed outside of the symmetry
class imposed by demanding a twist-free spacetime.

\subsection{Properties of the Brill X near-threshold solutions}

Here we describe three of the four main properties
of the solutions obtained tuning the Brill X initial data family to the threshold
of putative black hole formation : (1) collapse to small 
scales that appears to proceed in an approximately discretely self-similar (DSS) manner,
however with asymmetric scaling along the axial versus equatorial
directions such that the central collapsing region becomes more prolate
with each approximate echo; (2) as observed by the gravitational waves
escaping the collapsing region, the dominant emission
appears to come from two quadrupolar sources centered
near its poles; (3) the asymmetric scaling eventually leads to a bifurcation
into two, causally distinct collapsing regions (i.e. the local oscillation time scale
of each is a factor of a few times smaller than the light crossing time between them). 
The fourth main property, an approximate equipartition of gravitational
wave energy between the plus- and cross-polarized degrees of freedom,
is presented in Sec.~\ref{results_P}.

We conjecture that the bifurcation is a property of the threshold
collapse, as opposed to an ``initial condition focusing artifact''; namely,
post-bifurcation with additional fine tuning, several additional cycles of 
approximate DSS collapse will occur about one center (or both if exact
equatorial reflection symmetry is imposed), before a second bifurcation event occurs, etc.
Even though the radial {\em coordinate} profile we choose for the initial data
(\ref{X_ID}-\ref{P_ID}) is spherical, implying an initial
implosion of the ingoing component to $r=0$, the initial geometry is not
spherically symmetric, and we cannot argue that the initial inward
flux is not, in a more physical sense, concentrated about two points on the axis
on either side of the equatorial plane. If that is the case,
our initial condition is more a superposition of two collapsing
quadrupolar waves each collapsing to one of these points, and
if so, it would not be surprising to see such a double-quadrupolar
emission pattern upon fine tuning. And if so, the ``bifurcation''
is simply the time when the initial collapsing regions have evolved
to sufficiently small scales such that the light crossing time
between their focal points is larger than their local oscillation
period. This would imply there is only ever a single bifurcation tuning
to threshold with this initial data. Moreover the asymmetric scaling illustrated below
could then also largely be an artifact of this superposition\footnote{
Though it would be rather remarkable that then, in this most
dynamical nonlinear regime of strong field general
relativity, such a superposition property holds. Also
given how close the two focal points are as evidenced in the
middle panel of Fig.~\ref{psi4_snapshots}, it would be strange
that such a superposition could not be considered a spherical polar
$\ell=2$ mode {\em perturbation}, which should decay if there is an
underlying universal critical solution. Moreover,if two initial
data profiles that focus to two points can be superposed, why
not an arbitrary number that focus to an arbitrary number
of points within the overall scale of the initial data.}.

The evidence we present for near-threshold versus initial-data-focusing induced
bifurcation is minimal, in that
we only start to see a sign that the double-quadrupolar emitting structure is
developing post-bifurcation for the one lowest resolution case that we have
been able to tune the furthest to threshold; limited computational
resources have not allowed us to tune the higher resolution case this far yet.
However, based on the tuning needed for the first bifurcation, even the 
low resolution case is far from a second bifurcation that would help to
give stronger evidence. That the latter tuning is at the 13th decimal implies
double precision arithmetic alone might be insufficient to resolve this question,
unless ``better'' initial data can be found that bifurcates sooner, or not at all.

\subsubsection{Scaling relations}

\begin{figure}
    \centering
    \includegraphics[width=\columnwidth,draft=false]{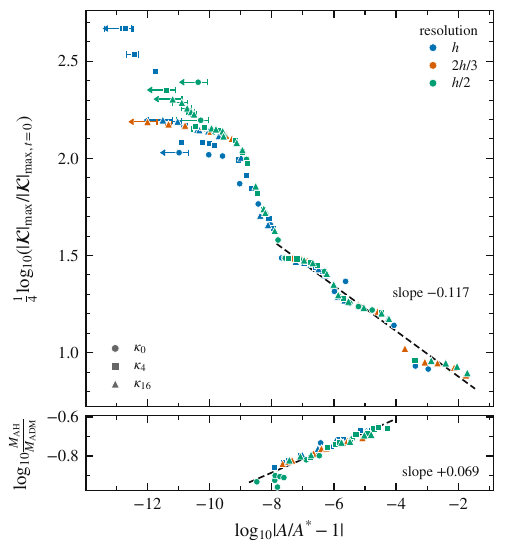}
\caption{
Scaling of lengths in near threshold collapse of the
Brill X family of initial data (see Table~\ref{table}),
as measured by the maximum value of the Kretschmann scalar (\ref{Kretch})
achieved during subcritical evolution (top panel), and
the initial AH mass for cases where AHs were found in 
supercritical evolution (bottom panel). Horizontal error bars
are purely from uncertainty in the critical amplitude $A^*$ for
each particular case.
Bifurcation here occurs
roughly between the 8th-10th decimal of tuning, where a clear
shift in the Kretschmann-based scaling relation is evident.
The quoted slopes in the panels come from a least-squares
fit of {\em all}~\footnote{
For a given $|A-A^*|$,
the difference in the full numerical solution obtained
with the different gauge parameters ($\kappa_0,\kappa_4,\kappa_{16}$)
is significantly less than that due to resolution, in particular
before the bifurcation, which justifies combining the different gauge cases.
The reason for trying these different parameters was
to attempt to tune closer to threshold post-bifurcation, but adjusting
them typically changes the numerical threshold $A^*$ at the 3rd-5th
decimal, requiring an expensive retuning, and we have not yet found
ideal gauge parameters in this regard.
}
the superposed data before the bifurcation,
{\em assuming} a linear relationship.
For the Kretschmann-based pre-bifurcation slope, assuming a Richardson
expansion for the numerical solution,
alternatively we can estimate this slope
as $-0.112\pm 7\%$, where the value is from the highest resolution
data, and the uncertainty comes from the convergence analysis (see Appendix~\ref{App_convergence}).
This data is {\em mildly} suggestive (to our eyes at least) that 
this trend, modulo a vertical shift, is beginning to emerge again post-bifurcation.
}
\label{BrillX_scaling_1}
\end{figure}

In Fig.\ref{BrillX_scaling_1} we show scaling of the maximum curvature
scale, measured via the Kretschmann scalar (\ref{Kretch}), reached
during subcritical evolution as a function of the distance
in parameter space from threshold, as well as the scaling
of initial AH mass for the subset of supercritical
cases where we have been able to find AHs. 
For a self-similar solution that is one-mode unstable,
and the amplitude of this unstable mode is proportional
to the distance to threshold in parameter space
for any one parameter family $A$ of initial
data crossing the threshold at $A=A^*$ (as expected for universality), one
expects the smallest
lengthscale $\ell$ to unfold (prior to censorship by black hole formation
in the supercritical case) to scale as
\be
\ell \propto |A-A^*|^\gamma.
\label{A_scaling}
\ee
A DSS self-similar solution would have a subleading oscillatory behavior
in this relationship (or periodic ``wiggle'') related to the echoing
exponent $\Delta$~\cite{Gundlach:1996eg,Hod:1996az}, 
which is evident in the data, but for simplicity
we ignore that here. A traditional DSS solution has a single $\gamma$,
which is {\em not} consistent with the data shown in Fig.\ref{BrillX_scaling_1},
albeit with the caveat that the AH measure is slicing dependent (and note
that the fourth-root of the Kretschmann scalar, as shown,
has dimensions of 1/length, hence the opposite sign slope to that of the AH-based measure).
Instead, at least heuristically, these two different measures
of DSS scaling support the argument of an increasing asymmetry within the collapsing core with time,
as the  maximum of the Kretschmann scalar is probing the smallest
local length scale, whereas the horizon forms about the entire
core, hence is sensitive to the largest scale there. 

\begin{figure}
    \centering
    \includegraphics[width=\columnwidth,draft=false]{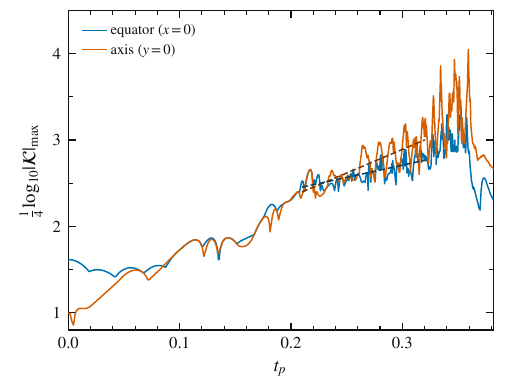}
\caption{
Scaling of the maximum magnitude of the Kretschmann scalar (\ref{Kretch})
along the axis ($y=0$) versus an equatorial slice ($x=0$),
as a function of central ($x=y=0$) proper time $t_p$, for
the most fine tuned (11 decimals) Brill X$_{\kappa4,h/2}$ dispersing solution.
This clearly shows that curvature grows more rapidly along the
axis than equatorial slice (the peaks of the former occur
at the poles of the collapsing regime, governing
the global extrema for the data shown in Fig.\ref{BrillX_scaling_1}).
To get a sense of the relative growth rates, we fit 
linear curves (dashed lines) to the data within the approximate DSS regime prior to bifurcation,
$t_p\in0.21..0.32$. The slopes of these
fits are $5.45\pm 0.3$ (axis) and $2.85\pm 0.3$ (equator), where the uncertainty
comes from shifting the fitting window at either end by $\pm 0.01$ (the uncertainty
from resolution is smaller). The sensitivity of the 
{\em ratio} of the slopes to the fitting window is less, $1.91 \pm 0.15$,
and this quantity is the key scale invariant result we can take
away from this figure (to normalize $t_p$ by $M_{ADM}$ scale
the $x$ axis by $\sim 32.1$---see Table~\ref{table}).
\label{BrillX_scaling_2}
}
\end{figure}

As a second measure of the asymmetric scaling, in Fig.~\ref{BrillX_scaling_2}
we show how the maximum magnitude of the Kretschmann scalar (\ref{Kretch})
evolves with time, when evaluated along the axis ($y=0$) versus an equatorial slice ($x=0$)
of the domain for a fine-tuned dispersal case.
At least for early, pre-bifurcation times the growth is consistent with 
being exponential as a function of central proper time,
with the growth rate along the axis roughly twice as fast as
that along the equator (though with the limited time window power-law growth cannot be ruled out).
For a self-similar solution, the growth rate must eventually
be faster than exponential, as a blowup is expected at the so-called 
accumulation point, in finite central proper time when tuned to threshold. 
That we have multiple scaling relations here, and a bifurcation, makes
it difficult to estimate the accumulation point without a more generalized ansatz for the
threshold solution.

The results presented so far give evidence for an asymmetric collapse; that this asymmetry
is leading to the core becoming ever more prolate is apparent from looking at the solution, albeit
this is slicing/coordinate dependent. For example,
the local maxima on axis evident in Fig.~\ref{BrillX_scaling_2}
occur in pairs, equidistant on either side of the equatorial plane;
the proper distance between them decreases by only around $40\%$ over the window identified 
as the pre-bifurcation DSS time frame, while the proper (half-maximum) width of each of these peaks
decreases by about a factor of 5 over the same time. This is roughly consistent
with the scalings indicated in Fig.~\ref{BrillX_scaling_1} if the former is associated
with AH mass scaling, while the latter with the curvature scaling.

\subsubsection{Gravitational wave emission}
\begin{figure*}[t]
    \centering
    \includegraphics[width=\textwidth,draft=false]{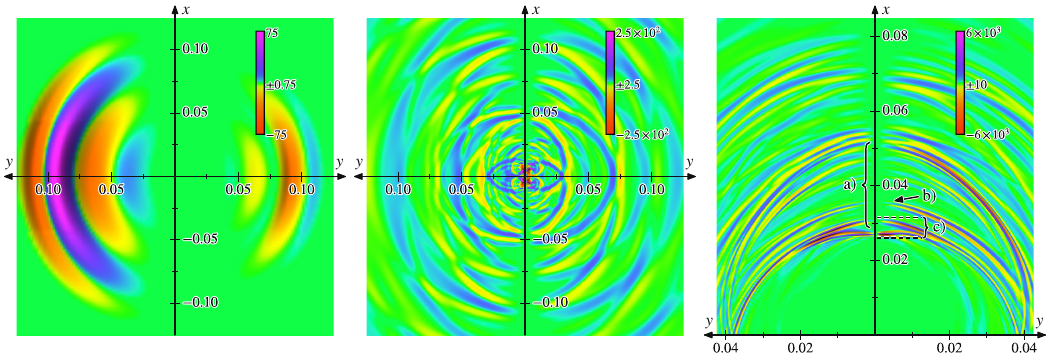}
\caption{
Snapshots of the real (right half-plane of each panel) 
and imaginary (left half-plane) of $\Psi_4\cdot \bar{r}$ from
three times of the most finely tuned Brill X$_{\kappa4,h}$ dispersal evolution
(and note that each panel uses a different symmetric-log colormap scale).
The coordinate times $t$ (central proper times $t_p$) 
from left to right are $0, 1.241, 1.5$ ($0,0.3327,0.4416$).
The ``chunky'' nature of the middle panel waveform
is largely {\em not} due to numerical artifacts:
the higher resolution $h/2$ case shows similar structure 
(we have not used the latter for this plot as we have not fine tuned
it as far as the $h$ case shown, where being closer to threshold
is important for the third panel). Instead it seems to more be a
result of multiple overtones of the dominant frequency being
present, and nearer the central ``wave zone'' 
issues in interpreting $\Psi_4$ as measuring outgoing radiation.
Though the key property we want to illustrate in the middle panel
is how the overlapping concentric circles of the dominant fronts
suggest the effective double-quadrupolar source explained in the text.
The right panel is well after dispersal began, and the waves
are now mostly free streaming on a background settling down to Minkowski
spacetime. We highlight three aspects of the wavefronts that point
to three key properties of the prior near-critical evolution.
The segment of the $x$ axis labeled by the brace $a)$ 
represents the distance between the bifurcated cores, i.e. the
wavefronts around the top part of the brace come from the last 
oscillation of the core that was on the $+x$ side of the equator,
whereas the bottom part of the brace marks the last oscillation
from the core on the $-x$ side of the equator. The ratio
of the wavelengths of these waves to the size of the brace illustrates
the extent of asymmetric collapse that has occurred.
The wavefronts pointed to by $b)$ are from the penultimate oscillation
that occurred on the $-x$ side of the equator. 
The brace $c)$ shows a splitting of the wavefronts from the ultimate oscillation
from the $-x$ side of the equator, hinting that this core is itself
an effective double-quadrupolar source being revealed by fine tuning.
That this splitting is not as apparent on the ultimate wavefront from
the other $+x$ core (top part of brace $a)$),
is that for this resolution and by this amount of fine tuning (13 decimals),
an $x=0$ reflection asymmetry has developed in the solution due to numerical error, and the fine-tuning
has effectively honed in on the $-x$ core (i.e. the $+x$ core has for a decimal
or two of tuning no longer been part of the threshold solution at this resolution). 
\label{psi4_snapshots}
}
\end{figure*}

Though the pre-bifurcation solution has complicated, oscillatory curvature dynamics
over the entire collapsing core (as viewed with near zero-shift, maximal slicing), 
the gravitational waves that escape the core appear to be dominated
by two quadrupolar oscillators, each centered at the local axis maxima
in the Kretschmann scalar evident in Fig.~\ref{BrillX_scaling_2} (and that
governs the scaling relation in Fig.~\ref{BrillX_scaling_1}).
During the first several cycles of collapse the distance between these
two centers is much smaller than the overall scale of the core,
and the waves appear to come from a single central source. As
collapse proceeds, since the distance between these centers
does not change much relative to the scale of the peaks,
as mentioned in the previous section,
the double-quadrupolar nature of the emission becomes more apparent.
We illustrate this by showing three snapshots of the
real and imaginary components of $\Psi_4$ in Fig.~\ref{psi4_snapshots}:
the left panel at the initial time, the middle panel at a time a bit
before bifurcation, and the right panel well past the onset
of dispersal. 

This effective double-quadrupolar source, as well as all the
asymmetric scalings described above, is consistent with either 
a pending bifurcation, or an initial data induced focusing artifact. 
The right panel of Fig.~\ref{psi4_snapshots} shows the only
minimal piece of evidence we can present at the moment that hints
that it is in fact a bifurcation. Namely, there it appears
as if a double-quadrupolar structure is again beginning to emerge
post-bifurcation. Unfortunately we have only been able to tune
the low resolution case this far (the higher resolution case has
become computationally very expensive to tune further). Also, we cannot
tune this lower resolution case further to see if a stronger
signal of this wavefront splitting develops, as our MG solver
is not yet robust enough for such deep hierarchies, and at this
level of tuning begins to fail before a super/sub critical decision can be made.

\subsection{Putative plus-polarized threshold instability} \label{results_P}
Since we have not been able to tune the Brill P
cases much further than earlier 
studies\footnote{Our difficulties tuning the P-polarized
cases are mainly for two reasons : it is much more
resolution demanding than the X-polarized case,
in that for a given maximum truncation error
parameter $\tau_{max0}$ the hierarchy deepens
more rapidly, as well as finer levels cover
larger volumes of the domain, at a comparable level of fine tuning.
Second, our MG algorithm is much less robust, for as of yet unknown
reasons, for the P-polarization dominated evolutions, and begins
to fail earlier in a fine tuning (at late evolution times) before sub/supercritical
decisions can be inferred.}, 
we will not describe
our results here for this case, except to mention
it qualitatively looks similar to the Brill X
case : approximate DSS-like collapse but clearly
asymmetric, the gravitational wave emission
appears to come from a double-quadrupole like source,
and the asymmetry is an increasing prolateness
that is trending to bifurcation. In aggregate these properties
have been found before and described in the literature---see in particular
the recent paper~\cite{Adhikari:2026ddm} comparing prior twist-free evolutions,
or the list of papers on the latter cited in the introduction.

Instead, we give evidence that
the pure plus polarized near-threshold solution, which by symmetry 
will remain that, is unstable to a cross polarized perturbation. 
Moreover, we show that the Brill X initial data near-threshold case
evolves to a solution that has a 
rough equipartition of plus and cross polarized radiation,
despite beginning with essentially the minimal amount
of plus polarized radiation possible with this family of initial
data, where the latter is sourced by nonlinearity. 
Note that we are {\em not} claiming that a generic twist-free
vacuum spacetime is in any way unstable to a cross polarized perturbation; rather,
we claim it is the vacuum, twist-free {\em near threshold} critical collapse solutions that are.

To show the instability, we construct the Brill X-perturbed P cases
as follows. First we tune $A_P$ for the Brill-P
cases (see Table~\ref{table}) as far as possible to the threshold $A^*_P$. Then, for
each resolution, for the X-perturbed cases, we fix $A_P=0.999 A^*_P$,
then use $A_X$ to tune to threshold\footnote{Perhaps a more straightforward
approach would be to pick some small $A_X$, then tune $A^*_P$ to threshold,
which should give equivalent results to those presented here if the latter is chosen to be $A_X=0.85$.
Though before we began this perturbation study we had the fine-tuned P cases
available, and the chosen strategy seemed more natural.
Also, at first we tried two smaller fractions
of $A^*_P$, giving $A^*_X\sim2.9$ and $\sim 5.4$, and though
they give consistent trends to that presented here, in terms of
the ratio of the amplitudes of the imaginary to real components of $\Psi_4$ or
$\Psi_0$ they are, in particular the $5.4$ case, a bit on the large
side to call a ``small perturbation''. However, they are still
small in terms of the resulting initial energy content of cross versus plus.
For the $A^*_X\sim 0.85$ case, the perturbation in $M_{ADM}$
measured by setting $A_X=0$ in the Brill X-perturbed P$_{h/4}$ case is
smaller than the estimated
truncation error of $\sim0.7\%$ in $M_{ADM}$ there. This
is consistent with the fact that the initial amplitudes
of $\Psi$ scale (roughly) linearly with $A$, but guided by
linear theory their energy content should scale as $A^2$.
}.

\begin{figure}
    \centering
    \includegraphics[width=\columnwidth,draft=false]{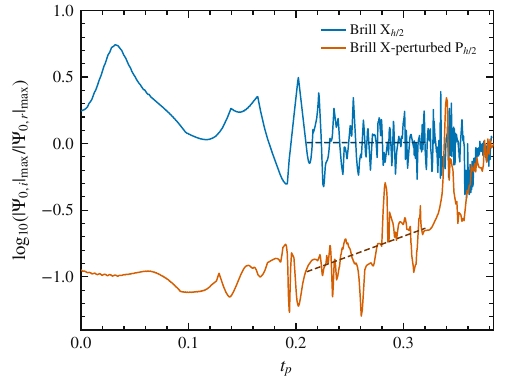}
\caption{
Evolution of the ratio of cross to plus polarization radiation
content of the near-threshold solutions, as measured
by maximum magnitudes of the imaginary and real components of $\Psi_0\cdot\bar r$ respectively,
from the most finely tuned Brill X$_{\kappa4, h/2}$ and Brill X-perturbed P$_{h/2}$
solutions (see Table~\ref{table}), as a function of central proper time $t_p$.
The dashed lines are from a least-squares fit to the average slopes of these
curves, over the same time interval as used in Fig.\ref{BrillX_scaling_2} (this
time window was chosen to focus in on the Brill X pre-bifurcation
window, which is {\em a priori} not relevant for this much less tuned
perturbed Brill P case, though it turns out this window does
nicely capture several cycles of near DSS behavior for the latter).
The slopes of these lines are $0.0 \pm 0.5$ for the Brill X$_{\kappa4, h/2}$,
while $3.0\pm 1.0$ for the Brill X-perturbed P$_{h/2}$ case, where the uncertainty
comes from both the scatter in the data and varying the endpoints
of the fitting window by $\pm 0.01$ on either end (uncertainty from numerical truncation error
in the solution is insignificant compared to this).
\label{P_instability}
}
\end{figure}

Fig.\ref{P_instability} illustrates the two results just described,
where we plot the ratio of maximum magnitudes of the imaginary to real components of $\Psi_0\cdot\bar r$,
from the most fine-tuned Brill X$_{\kappa4, h/2}$ and Brill X-perturbed P$_{h/2}$
solutions (see Table~\ref{table}), as a function of central proper time $t_p$.
We choose this particular measure of relative polarization content
as it most closely tracks, with time, properties of the solution presented
above in terms of the maxima of the Kretschmann scalar. Though
whether we use $\Psi_0$ or $\Psi_4$, or measure $\Psi_4$ at various
locations in the domain some distance outside of the strong-field
regime where the pre-dispersal maxima occur, we get similar results.
The disadvantage to doing the latter, though more slicing invariant,
is that it is quite costly to run the simulations far post-dispersal,
as then there are ever expanding small wavelength features that
the AMR algorithm tracks. One might also worry that we are getting
a skewed picture of the radiation content by measuring the ratios
in the interior; however, since here we have an axisymmetric spacetime, and both our coordinate
system and null tetrad used to build the NP scalars are adapted
to this (in particular our $\hat\phi$ azimuthal vector is pinned
to the direction of the Killing vector), in this case we believe
the results shown in Fig.\ref{P_instability} are robust (and again,
we have done spot-checks that measuring this ratio some distance
outside of the collapsing core gives consistent results).

Given that we cannot compute precise properties of the Brill-P
case (we have only tuned the medium (high) resolution case
to 6 (4) decimals), together with similar issues as for the Brill-X
case that the spacetime does not appear to follow standard DSS properties,
we will not attempt a calculation of the instability exponent $\lambda_X$ associated
with the X-polarized perturbation. Though for a rough
indication of its magnitude, the slope of $\sim 3$ shown in Fig.\ref{P_instability} for the X-perturbed ratio
is roughly 1/2 that of $\log_{10}|\mathcal{K}|_{max}/4$ (not shown) for this same case.

\section{Concluding Remarks} \label{conclusion}

Arguably the main take-away from the results presented here is 
that future studies addressing the leading order questions in axisymmetric vacuum critical 
collapse should not solely focus on twist-free spacetimes.
One such question is
to what degree threshold spacetimes exhibit universal properties. That will be challenging
to do, whether or not bifurcation is inherent to the putative universal solution.
If it is, that implies there is a longer time scale in the problem beyond
the echoing time scale of the approximate DSS-like dynamics between bifurcation
episodes, and this time scale will have to be resolved to understand
how all the decaying versus growing mode(s) behave.
On the other hand, one could argue that bifurcation is the ``smoking gun'' signal
that vacuum critical collapse is {\em not} universal; i.e. 
there is an underlying, traditional (single scaling symmetry) DSS 
solution, but it has a subdominant unstable mode that leads to bifurcation.
However, continuing to tune to threshold presumably this unstable
mode will continue to rear its head around the new collapsing cores,
and at that point it would be more semantics about how one classifies it.

If the bifurcation we have seen in this example is a focusing
artifact, the brute-force way to show this---more fine tuning leading
to no subsequent bifurcation---would be just as challenging from a computational
perspective. Then the focusing is effectively a ``decaying mode'', and one would
need to tune well past the point when two isolated cores are evident
to address questions of universality within their subsequent dynamics.
Alternatively, if a method could be devised to understand and 
control the level of focusing of the initial data, and from
the outset choose focusing to a single center, obtaining
evidence for or against universality is more likely to be within reach of 
double precision numerical methods.

It is amusing to speculate going the other direction in terms of genericity,
i.e. no symmetry assumptions. Avoiding the ``here there be dragons'' part of parameter space
that may reach extremal Kerr at threshold~\cite{Kehle:2024vyt,Dafermos:2025int}, if scalar field studies offer
guidance~\cite{MartinGarcia:1998sk,Garfinkle:1998tt,Choptuik:2004ha}, 
it is likely that modes carrying angular momentum will all decay,
evolving locally toward the generic axisymmetric critical solution. However, since the latter
bifurcates, this raises the question along which direction the axis of bifurcation
will set in; certainly that must be initial data dependent. Then, if bifurcation is a part of a
universal threshold solution, will that axis be preserved with subsequent bifurcations,
drift, or perform something more akin to a random walk. 
Another direction of amusing speculation, similar to that argued in~\cite{Marouda:2024epb}, relates to the relative stability
of critical solutions with different matter/energy content~\cite{MWC_rel_stab,Gundlach:2019wnk} : if bifurcation is a generic
part of vacuum critical collapse, then the bifurcation seen in some scalar field critical
collapse studies~\cite{Choptuik:2003ac,Baumgarte:2018fev,Gundlach:2024eds} (though not all; see~\cite{Reid:2023jmr}) 
could be due to the latter being nonlinearly unstable to gravitational wave perturbations. 

\begin{acknowledgments}
F.P. thanks David Garfinkle, Luis Lehner and Hengrui Zhu for stimulating
discussions related to this work, and
acknowledges support from NSF Grant No. PHY-2512075. 
Simulations were performed on the {\tt Stellar} and {\tt StellarAI}
clusters, managed and supported by Princeton Research Computing.

{\em Use of AI:}
This project began over two years ago, without AI assistance initially.
The preliminary investigations were with a generalized harmonic code, which showed
promise in the sense of maximal slicing with zero shift, but the difficulty
of implementing the latter to good approximation  with gauge source functions
spurred the transition to the Z4C formalism. AI assistance, through
Anthropic's Claude, began roughly six months ago, and was instrumental
in accelerating the project to completion in two key areas : identifying
the weak-hyperbolicity of exact maximal slicing with zero shift in Z4C,
and suggesting and implementing several improvements to the MG algorithm
that significantly increased its robustness in highly fine-tuned cases.
Details of this will be presented in~\cite{upcoming}.
AI also helped with other miscellanous coding, and making the
figures in this paper, and we verified those efforts.

\end{acknowledgments}

\appendix
\section{Convergence Results}\label{App_convergence}
Here we show results demonstrating a key convergence property of the code, namely
convergence of an independent residual of the full Einstein field equations (\ref{EFE}) to zero,
and comment on the accuracy of various properties extracted from solutions, and how 
their error bars in the main text were computed.

In theory, our code should give second order accurate results : though the
evolution routines are fourth order, both the initial data and lapse driver elliptic solvers
are only second order accurate, and therefore the latter dominates the convergence
properties. We do achieve this ``text book'' convergence in simple scenarios, e.g. unigrid evolution test cases,
or far from threshold cases with AMR where the same hierarchy, modulo different base resolution,
suffices. However, that is not practical for fine-tuned critical collapse due to the
exponentially sensitive nature of these solutions, reflected in the mesh hierarchies that develop.
In practice, for evolution of the most fine-tuned ID presented here, we 
typically achieve somewhere between first and second order global convergence of solution properties. 

There are two primary reasons for this. One is simply the nature of how the Berger and Oliger AMR
algorithm generates hierarchies given $\tau_{max}$, the maximum one-step truncation
error computed using a self-shadow hierarchy~\cite{Pretorius:2002}. For the X-polarized Brill ID,
we ran cases with up to three values of $\tau_{max0}=(64,19,8)\times 10^{-4}$ (see (\ref{tau_def})
for the relation between $\tau_{max}$ and $\tau_{max0}$),
and as in the main text, we label these with what would be the characteristic mesh spacings this would correspond to 
for a second order accurate scheme : $h,2h/3,h/2$. For the Brill X-perturbed P
case, we ran with $\tau_{max0}=(64,8,1)\times 10^{-4}$, corresponding to 
$h,h/2,h/4$ (this highest resolution is too expensive for fine-tuning
beyond several decimals).
When $\tau$ grows above $\tau_{max}$ in a region of a hierarchy with depth $L$, 
a new level $L+1$ at twice the resolution is introduced
that covers this region (plus a buffer); however, this regridding operation is only performed at discrete
time intervals, and there are occasionally times when runs at two adjacent base resolutions 
cover similar smallest scale features with a maximum finest level $L=L_f$ that differs by one (or more rarely even two)
between the two base resolution cases. The small scale features at $L=L_f$ 
dominate the convergence rate measured by the $\ell_2$ norm shown below. A second reason why these AMR solutions typically give
somewhat worse than text-book level convergence, even if care is taken to enforce identical hierarchies,
is truncation error artifacts (``noise'') are often introduced at refinement boundaries,
in particular (though not always) following regridding operations. These higher truncation
error ``spikes'' typically propagate into the bulk, though are somewhat mitigated by Kreiss-Oliger dissipation.

\begin{figure}
    \centering
    \includegraphics[width=\columnwidth,draft=false]{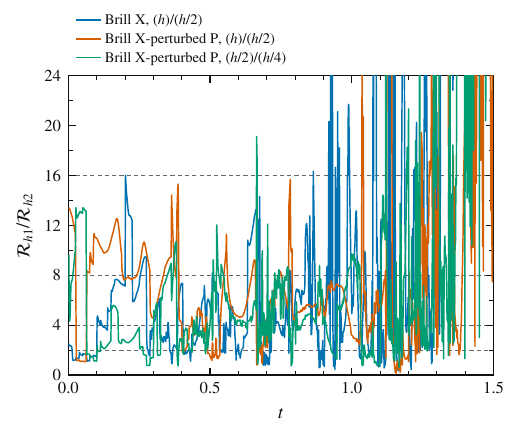}
\caption{
Ratios of the $\ell_2$ norm of an independent residual evaluation of the Einstein equations (\ref{EFE})
from sets of two different characteristic resolution runs of
the most finely tuned dispersal cases for the Brill X and Brill X-perturbed P
initial data. Horizontal lines show values expected for first (2) to fourth (16) order convergence.
As discussed in the text, the mesh hierarchies that unfold during evolution
are governed by a maximum truncation error threshold parameter $\tau_{max}$, and
the characteristic resolution parameters $h$ are only heuristic expectations
of how the former would relate to a base grid resolution $h$. We {\em do}
see closer to the expected second order convergence at times when mesh hierarchies
between two characteristic resolutions are similar; times of apparent anomalously low
convergence rates above correspond to situations where the lower resolution simulation
had additional refined levels covering the smallest
scale features (and these dominate the norm); and vice versa for times of anomalously high convergence rates.
Step-like features correspond to regridding operations that introduced or dropped finest level
grids, and the frequency of these increase with time as smaller spatio-temporal scales
unfold during the critical collapse.
\label{EFE_convergence}
}
\end{figure}

To illustrate the above for this study, in Fig.\ref{EFE_convergence} we show data demonstrating
convergence to a solution of the Einstein field equations (\ref{EFE}) with resolution.
Each line depicted shows the ratio of a norm of independent residuals
of (\ref{EFE}) as a function of time, $\mathcal{R}_{h1}/\mathcal{R}_{h2}$,
from solutions computed with two different characteristic resolutions $h_1$ and $h_2$.
Specifically, we compute an
independent discretization of (\ref{EFE}) applied to the solution, and take an $\ell_2$ norm of this
over a subset of points in the domain, giving $\mathcal{R}_{h}(t)$.
We exclude the compactified boundaries from this to avoid dealing with the coordinate singularities 
there, though other than that the results shown in Fig.\ref{EFE_convergence} do not 
vary much with which set of points we choose, as long as they include the central, finest
features of the solution. For this figure, the points included were
obtained by interpolation onto a uniform grid of size $512^2$ cells within a coordinate domain 
$(x\in 0..0.15, y\in 0..0.15)$,
where data from the finest AMR mesh solution overlapping any given point
was always used (i.e., the independent residual is always evaluated with
the full numerical solution on the finest AMR level,
and this is then interpolated
onto the uniform domain to simplify the calculation of the $\ell_2$ norm).

The complicated nature of the convergence properties of these
near-threshold AMR solutions, as implied by the data in Fig.\ref{EFE_convergence},
means we cannot simply assume second order convergence
when estimating uncertainties for quantitative results extracted from the
simulations. What we do then is first compute an effective rate of convergence.
For example, for the three characteristic resolutions used to estimate
the pre-bifurcation curvature slope of the Brill-X initial data shown in Fig.\ref{BrillX_scaling_1},
we have $(f_h,f_{2h/3},f_{h/2})=(-0.130,-0.117,-0.112)$,
where $f_h$ is the slope extracted from the set of simulations with characteristic resolution $h$.
Assuming an order of convergence $n$, we can use these numbers to solve
for $n$ from $\frac{f_h - f_{2h/3}}{f_{2h/3}-f_{h/2}}\approx\frac{(h)^n-(2h/3)^n}{(2h/3)^n - (h/2)^n}$;
for this set of data we get $n\approx 1.74$. We can then estimate the error
in the slope of the higher resolution data $f_{h/2}$ (for example) coming purely from truncation error
to be roughly of magnitude $|\frac{(f_{h/2}-f_{2h/3})(h/2)^n}{((h/2)^n - (2h/3)^n)}|\approx 0.008$,
or $\sim 7\%$ error. 
For error estimates where only two resolutions are available, we conservatively assume first order convergence.

\bibliography{references}% Produces the bibliography via BibTeX.

\end{document}